\documentclass{ws-mpla}

\usepackage[super,compress]{cite}
\usepackage{xcolor}
  
\usepackage{amsmath,amssymb,booktabs}
\usepackage{tikz}
\usepackage{pgfplots}
\usepgfplotslibrary{groupplots}
\pgfplotsset{compat=1.17}
\usepackage[verbose,hypertexnames=false]{hyperref}
\hypersetup{colorlinks=false,allbordercolors=blue,pdfborderstyle={/S/U/W 1},pdftitle={Center-of-Mass Velocity Fluctuations and Zitterbewegung in a Mixed-SU(2) Electron-Blob Model},pdfauthor={Ralf Hofmann and Thierry Grandou}}

\newcommand{\E}{\mathbb{E}}
\newcommand{\DE}{\mathcal{E}}
\newcommand{\Hinf}{H_{\infty}(T_0)}
\newcommand{\Rbar}{\bar{r}}
\newcommand{\wcm}{\mathbf X_{\rm cm}}
\newcommand{\vcm}{\mathbf V_{\rm cm}}

\title{The Electron's Rest-Frame Zitterbewegung in SU(2)$_{\rm CMB}\times$SU(2)$_{\rm e}$ Yang-Mills Thermodynamics}
\author{Thierry Grandou}
\address{Institut de Physique de Nice, UMR 7010\\
Universit\'e C\^ote d'Azur -- CNRS\\
17 rue Julien Laupr\^etre 06200 Nice, France\\
thierry.grandou@inphyni.cnrs.fr}
\author{Ralf Hofmann}
\address{Institut f\"ur Theoretische Physik, Universit\"at Heidelberg\\
Philosophenweg 12, D-69120 Heidelberg, Germany\\
r.hofmann@thphys.uni-heidelberg.de}

\begin{document}
\catchline{}{}{}{}{}
\maketitle

\begin{abstract}
Appealing to a model of the electron, which posits that its mass, charge and
electroweak mixing angle are due to a stabilised quantum droplet of
deconfining and mixed $SU(2)_{\rm e}\times$SU(2)$_{\rm CMB}$ bulk thermodynamics
containing associated, perturbed BPS monopoles of known breathing frequencies,
we consider the jitter of center-of-mass motion of this system (Zitterbewegung). Assuming the embedding plasma to be at rest, we compute the root-mean-square position, jump length, and velocity of the droplet's center of mass subject to a homogeneous probability density for monopole location and a plausible single-period re-set probability. We compare our results with those from
Dirac theory on the operator level.

\end{abstract}

\section{Introduction}

Following the spirit of Schr\"odinger's nonrelativistic equation to describe a material particle in terms of a wave field, Dirac's formulation of relativistic wave mechanics for a spin-1/2 particle was the result of a
consequent pursuit of de Broglie's discovery that the assumption of the rest mass $m_0$ of the particle representing an
internal clock of angular frequency $\Omega_0$ (a standing wave) by virtue of $m_0=\hbar\Omega_0$ implies, upon a Lorentz boost subject to a speed $\vec{v}$, a propagating wave. The wave vector $\vec{k}=\frac{2\pi}{\lambda}\hat{k}$ is related to the momentum $\vec{p}=\frac{m_0\vec{v}}{\sqrt{1-\frac{v^2}{c^2}}}$ of the particle as $\vec{p}=\hbar\vec{k}$. Here $c$ and $\hbar$ are the speed of light in vacuum and Plancks reduced quantum of action, both set equal to unity in the following, and $\lambda$ is the wave length.

Already soon after the inception of Dirac's relativistic generalisation of Schr\"odinger's equation for the force-free motion of a spin-1/2 particle-wave $\psi$, $-i\partial_t\psi+H\psi=0$ with
\begin{equation}
\label{DE}
H=\vec{\alpha}\cdot\vec{p}+\alpha_4 m_0\,,
\end{equation}
Dirac's equation was analysed by Breit \cite{Breit1928}. He found that the $4\times4$ matrices $\alpha_k$ ($k=1,2,3$) in some sense play the role of velocity components $v_k$
while $\alpha_4=\sqrt{1-\vec{v}^2}\,{\bf 1}_4$. Based on Heisenberg's uncertainty relation, Breit insisted that for a massive particle typical values\footnote{The root-mean-square of many measurements.} of these velocity components are unity in spite of what would naively be suggested by the finite spatial momentum $\vec{p}$ of the particle. Schr\"odinger \cite{Schrodinger:1930mpi} made Breit's assertion explicit on the operator level by integrating the equation for the particle's position $x_k$ to obtain
\begin{equation}
\label{Schrpos}
x_k(t)=a_k+H^{-1} p_kt+\frac{i}{2}H^{-1}\eta_k\exp(2iHt)\,,
\end{equation}
where $a_k$ and $\eta_k$ are constant matrices, the elements of the latter roughly being unity. While the interpretation of the first two terms in Eq.\,(\ref{Schrpos}) is obvious, the last term represents an oscillatory motion whose amplitude for a slowly moving particle typically is of the order of $\frac12\frac{\lambda_C}{2\pi}=\frac{1}{2m_0}$, $\lambda_C$ denoting the Compton wave length. By differentiating Eq.\,(\ref{Schrpos}) w.r.t. $t$ one infers that the typical speed per coordinate due to oscillatory motion is of order unity.

Schr\"odinger interprets this jittery motion or Zitterbewegung as evidence for an
extended structure of an electron\footnote{Taken as motion in the plane perpendicular to $\vec{p}$, this structure becomes irrelevant in the limit $\vec{v}^2\to 1$, however, see also \cite{MeinertHofmann2024}. The common view in collider physics that the electron should be regarded a point particle is justified by this structure revealing itself at slow motion only.} and goes on by making an operator-level case for $-4i\vec{\alpha}\times\vec{\alpha}$ being the spin component of the total, conserved angular momentum.
He then concludes that there are variable parts in spin and orbital angular momentum which cancel one another in the total angular momentum. Finally, he relates the constant part of spin angular momentum to Zitterbewegung occuring with the according ``lever arm'' and ``micro-momentum''.

In \cite{Pryce1948} Pryce takes Schr\"odinger's deliberations to the level of expectation values in noting that the multiplication of a momentum eigenstate $\psi_p$ by the position operator $\vec{x}$  generates negative-energy components. Therefore, naive position does not lend itself to one-particle interpretations, and thus is not an observable of the one-particle sector. Rather, he introduces a system's covariant positional center and internal angular momentum with noncommuting coordinates by weighing with according components of the energy-momentum tensor in the (extended) particle's rest frame. Due to their covariance, these can straight-forwardly be subjected to a Lorentz boost. In this way, Pryce introduces {\sl observable projections} of ordinary non-observable position and angular momentum operators which he associates with time averages due to many successive measurements. He notices that these averages are void
of the effects introduced by microscopic Zitterbewegung. However,
one still may average over the {\sl square} of the position and
angular-momentum operators discussed by Schr\"odinger for many successive
measurements and thereby track the effects of internal quantum structure.

In this spirit Barut and Bracken \cite{BarutBracken1981} introduce an internal momentum operator together with Schr\"odinger's oscillatory coordinate and also a spin generator in the electron's rest frame for which they posit the simplest non-canonical commutators to
interprete Zitterbewegung as an internal charge oscillation subject to a finite-dimensional Hilbert space (amplitude-constrained oscillations). To elevate the system to finite center-of-mass  momentum boost generators are added such that a non-compact SO(3,2) dynamical algebra is formed, and the boosted system obeys the Dirac equation in momentum space.

The purpose of the present letter is to show that Zitterbewegung of the
center-of-mass position in the rest frame of the electron is a
consequence of the model proposed in \cite{MeinertHofmann2024} subject
to pure SU(2)$_{\rm CMB}\times$SU(2)$_{\rm e}$ Yang-Mills thermodynamics
under assumptions that are in line with the above interpretations of
this phenomenon based on the Dirac equation. Namely, we demonstrate for the rest frame, where plasma temperature, electroweak mixing angle, and droplet charge are consequences of thermodynamical stability, that an
unbiased distribution of the position of internally breathing
monopoles (the electron's charge inducers) with according re-sets discontinuously invoked
by a resonance phenomenon triggered by the breathing frequencies interacting
with the quantum of action provided by a caloron center yields root-mean-square values of the center-of-mass position, jump length, and speed under quite general, justifiable assumptions. When comparing these with operator-level Dirac theory we observe agreement of orders of magnitude.

This letter is organised as follows. Section~\ref{ModelParam} states the model parameters, Sec.~\ref{Posres} derives the center-of-mass position and it root-mean-square value. Sec.~4 introduces the positional re-set process (stochastic re-set model) for monopoles as a resonance phenomenon and computes the root-mean-square values of jump length and velocity of the center of mass. Section~5 compares these results with the operator-level values of \cite{Schrodinger:1930mpi,BarutBracken1981}. Finally, Sec.~6 provides a summary  and outlines future activity.

\section{Model Parameters and their Interpretations\label{ModelParam}}

To describe the electron as one-fold selfintersecting center-vortex loop
in SU(2)$_{\rm e}$ with the intersection region forming a thermal droplet
subject to mixing and deconfining bulk plasmas of SU(2)$_{\rm e}$ and SU(2)$_{\rm CMB}$ Yang-Mills thermodynamics, embedding their associated breathing BPS monopoles, we use the parameter values reported in \cite{MeinertHofmann2024}: $\lambda_0=\frac{2\pi T_0}{\Lambda_{\rm e}}=16.3$ ($T_0$ the temperature at which the mixed deconfining-phase bulk plasma exerts zero pressure, $\Lambda_e$ the Yang-Mills scale of SU(2)$_{\rm e}$), $e_e\equiv e(\lambda_0)=14.88$ (the value of the effective deconfining coupling for the SU(2)$_{\rm e}$ part of the plasma), $\theta_W=30.84^\circ$ (the value of the electroweak mixing angle computed from plasma stability), and $\Hinf=\pi T_0$ (the value of maximally nontrivial caloron holonomy~\cite{LeeLu1998,KraanVanBaal1998II,Nahm1980,Nahm1983-4} leading to equal monopole and antimonopole masses during caloron dissociation~\cite{Diakonov2004} triggering electron-positron pair creation). Also, we have $e_C\equiv e(\kappa^{-1}\lambda_0)\simeq 4\pi/\sqrt{2}$ (the value of the effective deconfining coupling for the SU(2)$_{\rm CMB}$ part of the plasma),
\begin{equation}
\label{elemasshol}
m_{e}=17.33\,\Hinf\,,
\end{equation}
($m_{e}$ the electron's rest mass), and $r_0=5.09\Hinf^{-1}$ (the radius of the entire droplet). Effectively, monopole masses are equal:
\begin{equation}\label{monmass}
M_e = \Hinf\,\frac{4\pi}{e_e}\cos\theta_W = M_C = \Hinf\,\frac{4\pi}{e_C}\sin\theta_W=0.7251\,\Hinf\,.
\end{equation}
Since they are embedded in the confining phase of SU(2)$_{\rm e}$ (and the Cosmic Microwave Background (CMB) in association with SU(2)$_{\rm CMB}$ \cite{bookHofmann}) center-vortex sections attached to the droplet carry no mass. We define monopole-mass fractions $w_e, w_C$ of the entire droplet mass $m_e$ as
\begin{equation}
w_e=\frac{M_e}{m_e}\,,\qquad w_C=\frac{M_C}{m_e}\,.
 \label{eq:weights}
\end{equation}
Numerically, the monopole masses $M_e$ and $M_C$ add up to $1.450\,\Hinf$ which is to be compared with $m_e$ in Eq.\,(\ref{elemasshol}). This justifies the treatment of the plasma volume of the droplet as a stationary background. According to an argument put forward
in \cite{MeinertHofmann2024} to describe the thick boundary shell of the droplet (the radial region where preconfining and confining phases mix in SU(2)$_{\rm e}$) one needs to
constrain positional re-sets (or {\sl quantum leaps}) of the SU(2)$_{\rm e}$ monopole to $0\le r\le\Rbar$ with
\begin{align}
\label{dropletradius}
\Rbar\equiv\frac{3}{4}r_0=3.8175\,\Hinf^{-1}\,.
\end{align}
Assuming that this is also true for the SU(2)$_{\rm CMB}$ monopole yields
lower bounds for the root-mean-square values of the droplets center-of-mass position $\wcm(t)$,
the center-of-mass position jump length $\Delta\wcm$, and the center-of-mass speed $\mathbf v_{\rm cm}$ in a spatial coordinate
system where the center of the embedding plasma coincides with the origin.

\section{Center-of-Mass Fluctuations\label{Posres}}

Following the discussion in the Introduction we describe the average over many successive measurements as an ensemble average over possible monopole positions (quantum ergodicity). Due to frequent re-sets (or quantum leaps interpreted as resonance phenomena induced by the vibrational state of a given monopole \cite{Fodor2004,Forgacs2004} interacting with Planck's
quantum of action originating from Euclidean winding on the SU(2) group manifold of the  respective caloron center supporting the plasma state \cite{HofmannKaviani2012}, see also
Sec.\,\ref{COMvelfluc}) the monopole position $\mathbf X_i$ ($i=e,C$) is sampled with homogeneous probability density
\begin{equation}
 \rho(\mathbf x)=\frac{3}{4\pi \Rbar^3}\,\mathbf 1_{\{|\mathbf x|\le \Rbar\}}\,,
\label{eq:uniform}
\end{equation}
where $\mathbf 1_{\{|\mathbf x|\le \Rbar\}}$ denotes the characteristic function. This
sampling in space represents the distribution of monopole positions according to many re-sets in time. As a consequence, the expectation of monopole position is
\begin{equation}
\E[\mathbf X_i]=\mathbf 0\,.
\end{equation}
Since, under the above observations, the center of mass of the entire droplet is given as
\begin{equation}
 \wcm(t)=w_e\mathbf X_e(t)+w_C\mathbf X_C(t)\,,
 \label{eq:cm}
\end{equation}
we have from Eq.\,(\ref{eq:uniform})
\begin{equation}
 \E[\wcm(t)]=\mathbf 0
 \quad\Longrightarrow\quad \E[\vcm(t)]=\frac{d}{dt}\E[\wcm(t)]=\mathbf 0\,.
 \label{eq:meanvelocity}
\end{equation}
This is in agreement with the observable center-of-mass position and velocity constructed in \cite{Pryce1948} depending smoothly on time.

\noindent At the same time, the mean square of $\mathbf X_i$ is
\begin{equation}
 \E[|\mathbf X_i|^2]
 =\int_{|\mathbf x_i|\le \Rbar}|\mathbf x_i|^2
       \frac{3}{4\pi \Rbar^3}\,d^3x_i
   =\frac{3}{\Rbar^3}\int_0^{\Rbar} r_i^4\,dr_i
   =\frac{3\Rbar^2}{5}\,.
 \label{eq:position-second-moment}
\end{equation}
Since the positions $X_i$ are independent, see also Eq.\,(\ref{eq:cross-species-zero}) below, this gives the mean-squared value of the droplet's center-of-mass position as
\begin{equation}
 \E[|\wcm|^2]=\frac{3\Rbar^2}{5}(w_e^2+w_C^2)\,.
\end{equation}
Numerically, the root-mean-square value of the center-of-mass position of the droplet thus is
\begin{equation}
 \sqrt{\E[|\wcm|^2]}\simeq 0.0458\,\Rbar=0.175\,\Hinf^{-1}\,.
\end{equation}
Comparing with Eqs.\,(\ref{elemasshol}) and (\ref{dropletradius}), we conclude that
\begin{equation}
\label{root-mean-squarevalcompos}
 \sqrt{\E[|\wcm|^2]}\simeq 0.0344\,r_0\simeq 3.03\,m_e^{-1}\,.
\end{equation}
That is, typically, Zitterbewegung, seen as a fluctuation of the radial distance of the center-of-mass from the origin, has an amplitude
of more than 3.4\,\% of the droplet radius or of more than three times the reduced Compton wave length.

\section{Positional Re-set Process and Center-of-Mass Velocity Fluctuations\label{COMvelfluc}}

Each monopole holds its position between resets. The angular breathing frequencies $ \Omega_e,\Omega_{C}$ and breathing periods $\tau_e,\tau_C$ are \cite{MeinertHofmann2024,Fodor2004,Forgacs2004}
\begin{eqnarray}
 \Omega_e&=&e_e\cos\theta_W\,\Hinf\,,\qquad \tau_e=\frac{2\pi}{\Omega_e}\,,\nonumber\\
 \Omega_{C}&=&e_C\sin\theta_W\,\Hinf\,,\qquad
 \tau_C=\frac{2\pi}{\Omega_{C}}\,.\ \ \ \ \
 \label{eq:periods}
\end{eqnarray}
Although the mean center-of-mass velocity vanishes,
see Eq.\,(\ref{eq:meanvelocity}), the root-mean-square of it does not.

Re-sets are discontinuous changes in time of a monopole's position within the allowed radial
region $0\le r\le \Rbar$. These positional changes arise due to the backreaction of the quantum plasma, mediated by Planck's quantum of action provided by the center of the supporting caloron \cite{HofmannKaviani2012}, onto the (long-time) breathing frequency of
the perturbed BPS monopole given in Eq.\,(\ref{eq:periods}), see
\cite{Fodor2004,Forgacs2004} for analyses in the 4D
adjoint Higgs model of the long-time oscillation based on a full numerical solution (conducted in suitably transformed field variables on a lattice) and linear perturbations (quasi-normal modes), respectively. As a quantum resonance phenomenon this is analoguous to the de-excitation of an excited atomic state by external radiation of a frequency equal to the frequency of the associated level difference (stimulated emission). Here, we assume that a re-set casts a given monopole position into another one without introducing any translatory motion of this monopole\footnote{This is plausible since the monopole interacts with the radiation pressure of the surrounding plasma, leading to rapid slow-down. A refinement of the model, which includes residual monopole motion, would have to prescribe a distribution of possible speed values as a function of the time elapsed from the last re-set.}, independently of the outcome of the previous re-set. Since a re-set is perceived as the exit event of a quantum resonance phenomenon its probability $p_i(\Delta t)$ as a function of elapsed time $\Delta t$ from the latest re-set is zero for $\Delta t=0$ and unity
for $\Delta t=\tau_i$. We assume that the interpolation of these two boundary values is modelled
by a power law
\begin{equation}
p_i(\Delta t)=\left(\frac{\Delta t}{\tau_i}\right)^{1+\gamma}\,,
 \qquad (0\le\Delta t\le \tau_i,\gamma>0)\,.
 \label{eq:reset-probability}
\end{equation}
The exponent $\gamma$ is real and must be positive to generate a finite root-mean-square value of the center-of-mass velocity
\begin{equation}
 \mathbf v_{\rm cm}(t,\Delta)=\frac{\wcm(t+\Delta t)-\wcm(t)}{\Delta t}\,,
\end{equation}
see Eq.\,(\ref{eq:root-mean-square-velocity}).

Averages are performed over monopole
positions $X_i$ and $0\le\Delta t\le\tau_i$, see below. We have $\E[\mathbf v_{\rm cm}(t,\Delta)]=0$ for the same reason that $\E[\vcm(t)]=\frac{d}{dt}\E[\wcm(t)]=\mathbf 0$. Since positional sampling corresponds to the sampling over the results of many
re-sets averages do not depend on the dummy time variable $t$.

\noindent Let us define
\begin{equation}
 \Delta\mathbf X_i=\mathbf X_i(t+\Delta t)-\mathbf X_i(t)\,,
 \qquad
 \Delta\wcm=w_e\Delta\mathbf X_e+w_C\Delta\mathbf X_C= \mathbf v_{\rm cm}(t,\Delta)\,\Delta t
 \label{eq:increment-definitions}
\end{equation}
such that $\mathbf v_{\rm cm}=\frac{\Delta\wcm}{\Delta t}$. We call $\Delta\wcm$ the jump length of the center-of-mass position and compute
\begin{align} 
 \E\!\left[|\Delta\mathbf X_i|^2\right]
 &=\E[|\mathbf X_i(t+\Delta t)|^2]
   +\E[|\mathbf X_i(t)|^2]
   -2\,\E[\mathbf X_i(t+\Delta t)]\mathbin{\cdot}\E[\mathbf X_i(t)]
   \nonumber\\
 &=2\frac{3\Rbar^2}{5}=\frac{6\Rbar^2}{5}.
 \end{align}
for the case, associated with probability $p_i(\Delta t)$,
that a re-set has taken place between $t$ and $t+\Delta t$. On the other hand, the case that no re-set has taken place during this period associates with probability $1-p_i(\Delta t)$, and we have
\begin{align}
 \E\!\left[|\Delta\mathbf X_i|^2\right]
 &=\E[|\mathbf X_i(t+\Delta t)|^2]
   +\E[|\mathbf X_i(t)|^2]
   -2\,\E[\mathbf X_i(t+\Delta t)\cdot\mathbf X_i(t)]
   \label{eq:increment-no-reset-branch}\nonumber\\
 &=2(\E[|\mathbf X_i(t)|^2]-\E[|\mathbf X_i(t)|^2])=0\,.
\end{align}
Therefore,
\begin{equation}
\DE[|\Delta\mathbf X_i|^2]
 \equiv[1-p_i(\Delta t)]\,0+p_i(\Delta t)\frac{6\Rbar^2}{5}
 =\frac{6\Rbar^2}{5}p_i(\Delta t)\,.
 \label{eq:single-increment-variance}
\end{equation}
Moreover, due to the independence of the two gauge theories $SU(2)_{\rm e}$ and
SU(2)$_{\rm CMB}$ we have
\begin{equation}
 \E[\Delta\mathbf X_e\mathbin{\cdot}\Delta\mathbf X_C]
 =\E[\Delta\mathbf X_e]\mathbin{\cdot}\E[\Delta\mathbf X_C]
 =0\,.
 \label{eq:cross-species-zero}
\end{equation}
As a consequence, we derive
\begin{eqnarray}
 \DE[|\Delta\mathbf X_{\rm cm}|^2]
 &=&w_e^2\DE[|\Delta\mathbf X_e|^2]
   +w_C^2\DE[|\Delta\mathbf X_C|^2]
   +2w_ew_C\DE[\Delta\mathbf X_e\mathbin{\cdot}\Delta\mathbf X_C]
 \nonumber\\
 &=&\frac{6\Rbar^2}{5}\left[w_e^2p_e(\Delta t)+w_C^2p_C(\Delta t)\right]\nonumber\\
 &=&m_e^{-2}\sum_{i\in\{e,C\}}A_i
       \left(\frac{\Delta t}{\tau_i}\right)^{1+\gamma},
 \label{eq:cm-increment-second-moment}
\end{eqnarray}
where $A_i\equiv\frac65(m_e\Rbar)^2w_i^2\simeq 9.1943$, see Sec.\,\ref{ModelParam}.
Performing separate averages over $\Delta t$ within each period $\tau_i$, we arrive at
\begin{eqnarray}
 \overline{\DE[|\Delta\mathbf X_{\rm cm}|^2]}
 &\equiv&\frac{6\Rbar^2}{5}\sum_{i\in\{e,C\}}
       \frac{w_i^2}{\tau_i}\int_0^{\tau_i}p_i(\Delta t)\,d\Delta t
 =\frac{6\Rbar^2}{5(2+\gamma)}(w_e^2+w_C^2)\nonumber\\
 &\simeq&\frac{0.0612284}{2+\gamma}\Hinf^{-2}
 =\frac{18.3887}{2+\gamma}\,m_e^{-2}\,,
 \label{eq:period-averaged-numeric}
\end{eqnarray}
where the overline on the left-hand side indicates that $\Delta t$ averages have been performed.
Taking the square root of Eq.\,(\ref{eq:period-averaged-numeric}), one has
\begin{equation}
 \sqrt{\overline{\DE[|\Delta\mathbf X_{\rm cm}|^2]}}
 =\frac{4.2882}{\sqrt{2+\gamma}}\,m_e^{-1}.
 \label{eq:period-averaged-increment-root-mean-square}
\end{equation}
Finally, combining Eqs.\,(\ref{eq:cm-increment-second-moment}) and (\ref{eq:increment-definitions}) yields
\begin{equation}
\overline{\DE[|\mathbf v_{\rm cm}|^2]}
 =\frac{6\Rbar^2}{5\gamma}\left(\frac{w_e^2}{\tau_e^2}+\frac{w_C^2}{\tau_C^2}\right)
 =\frac{0.142666}{\gamma}\,,
 \label{eq:root-mean-square-velocity}
\end{equation}
or, taking the square root,
\begin{equation}
 \sqrt{\overline{\DE[|\mathbf v_{\rm cm}|^2]}}
 =\frac{0.377712}{\sqrt{\gamma}}\,.
 \label{eq:root-mean-square-speed}
\end{equation}

\section{Comparison with operator-level Dirac theory}

In Dirac theory the rapidly oscillatory coordinate $\xi_i$ of position is given by the last term in Eq.\,(\ref{Schrpos}) \cite{Schrodinger:1930mpi}. In the rest frame this gives the characteristic operator-level root-mean-square value $\sqrt{\langle\xi_k^2\rangle}=1/(2m_e)\equiv A_{D,k}^{\rm root-mean-square}$ per component ($k=1,2,3$). The corresponding velocity component is $\alpha_k$. Since $\alpha_k^2={\bf 1}_4$, its root-mean-square value is unity: $v_{D,i}^{\rm root-mean-square}\equiv\sqrt{\langle\alpha_k\rangle}=1$. Barut and Bracken \cite{BarutBracken1981} formulate the rest-frame internal motion as a finite-dimensional oscillator. In their notation, $\lambda=1/m_e$, and their stationary-state uncertainties are $\Delta Q_k=\lambda/2$ and $\Delta P_k=1/\lambda=m_e$. Using $\dot Q_k=P_k/m_e$ therefore also yields the root-mean-square values $\Delta Q_k=1/(2m_e)=A_{D,i}^{\rm root-mean-square}$ and $\Delta\dot Q_k=1=v_{D,k}^{\rm root-mean-square}$.

Isotropy demands that the root-mean-square value of a vector must be divided by $\sqrt{3}$. According to Eqs.\,(\ref{eq:period-averaged-increment-root-mean-square}) and (\ref{eq:root-mean-square-speed}) we thus have
\begin{align}
 \mathcal R_X(\gamma)
 &\equiv\frac{\sqrt{\overline{\DE[|\Delta\mathbf X_{\rm cm}|^2]}/3}}
 {A_{D,k}^{\rm root-mean-square}}
 =\frac{4.9516}{\sqrt{2+\gamma}},
 \label{eq:ratio-amplitude}\\
 \mathcal R_v(\gamma)
 &\equiv\frac{\sqrt{\overline{\DE[|\mathbf v_{\rm cm}|^2]}/3}}
 {v_{D,k}^{\rm root-mean-square}}
 =\frac{0.21801}{\sqrt{\gamma}}\,.
 \label{eq:ratio-velocity}
\end{align}

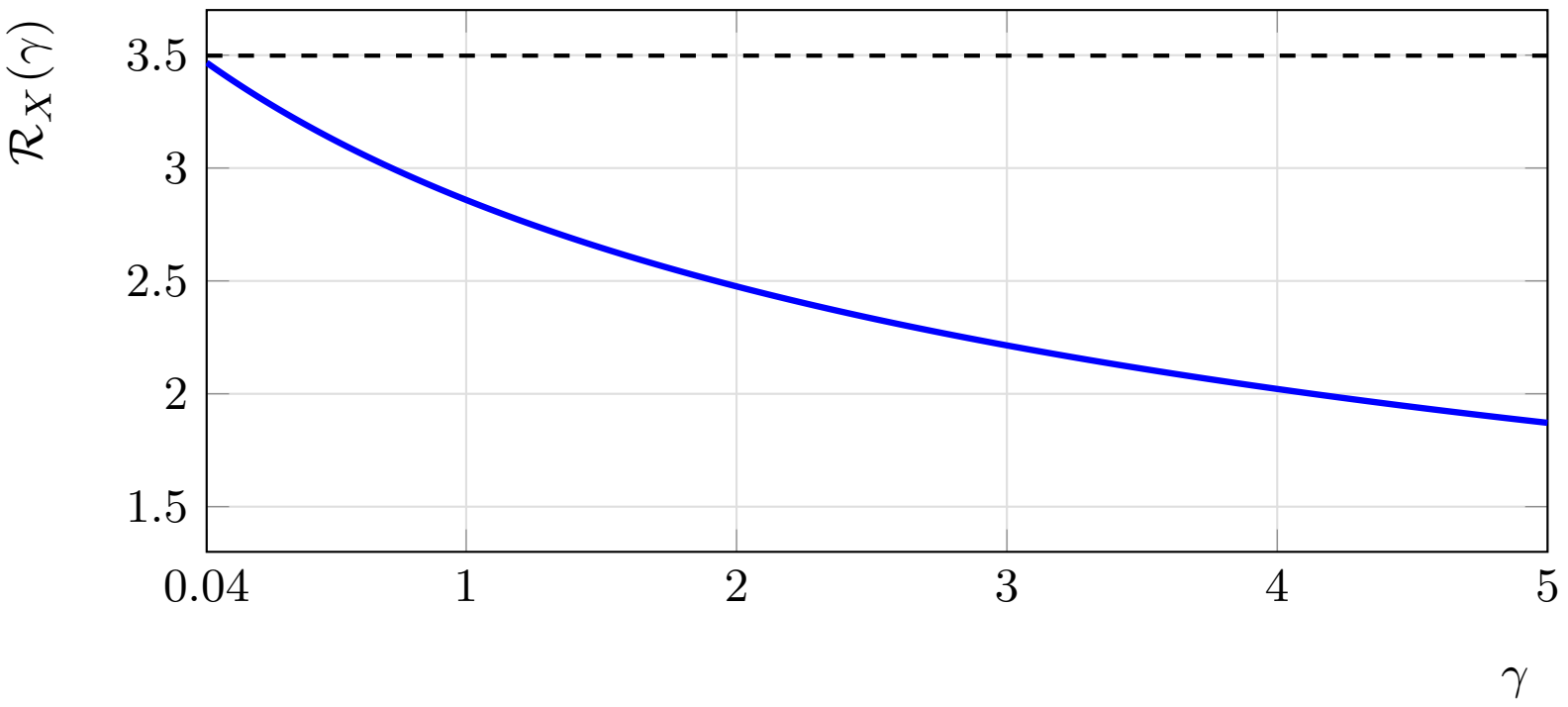
\begin{figure}[!t]
\centering
\begin{tikzpicture}
\begin{axis}[
 width=0.83\textwidth,height=5.2cm,
 axis lines=box,
 xmin=0.04,xmax=5,ymin=1.3,ymax=3.7,
 xtick={0.04,1,2,3,4,5},
 xticklabels={$0.04$,$1$,$2$,$3$,$4$,$5$},
 ytick={1.5,2,2.5,3,3.5},
 xlabel={$\gamma$},ylabel={$\mathcal R_X(\gamma)$},
 xlabel style={at={(axis description cs:1,-0.18)},anchor=north east},
 ylabel style={at={(axis description cs:-0.10,1.02)},anchor=south east},
 grid=major,major grid style={gray!25},
 tick label style={font=\small},label style={font=\small}]
\addplot[blue,very thick,domain=0.04:5,samples=300] {4.9515867/sqrt(2+x)};
\addplot[black,dashed,thick,domain=0.04:5,samples=2] {3.498};
\end{axis}
\end{tikzpicture}
\caption{The solid curve shows the ratio of the root-mean-square value of jump
length per coordinate to the Dirac value $1/(2m_e)$, see Eq.\,(\ref{eq:ratio-amplitude}),  while the dashed horizontal line represents the ratio of the root-mean-square value of center-of mass position per coordinate $3.03\,m_e^{-1}/\sqrt{3}$, see Eq.\,(\ref{root-mean-squarevalcompos}), to the Dirac operator-level component value $1/(2m_e)$. This latter ratio is $3.50$. Both ratios coincide in the limit $\gamma\to 0$.}
\label{fig:amplitude-ratio}
\end{figure}

\begin{figure}[!t]
\centering
\begin{tikzpicture}
\begin{axis}[
 width=0.83\textwidth,height=5.2cm,
 axis lines=box,
 xmin=0.04,xmax=5,ymin=0,ymax=1.2,
 xtick={0.04,1,2,3,4,5},
 xticklabels={$0.04$,$1$,$2$,$3$,$4$,$5$},
 ytick={0,0.2,0.4,0.6,0.8,1.0,1.2},
 xlabel={$\gamma$},ylabel={$\mathcal R_v(\gamma)$},
 xlabel style={at={(axis description cs:1,-0.18)},anchor=north east},
 ylabel style={at={(axis description cs:-0.10,1.02)},anchor=south east},
 grid=major,major grid style={gray!25},
 tick label style={font=\small},label style={font=\small}]
\addplot[red,very thick,domain=0.04:5,samples=300] {0.21801/sqrt(x)};
\end{axis}
\end{tikzpicture}
\caption{Ratio of the model's per-coordinate root-mean-square velocity to the Dirac operator-level component value unity (speed of light in vacuum in natural units), see Eq.\,(\ref{eq:ratio-velocity}). Note that $\mathcal R_v(\gamma=0.0475)=1$.}
\label{fig:velocity-ratio}
\end{figure}
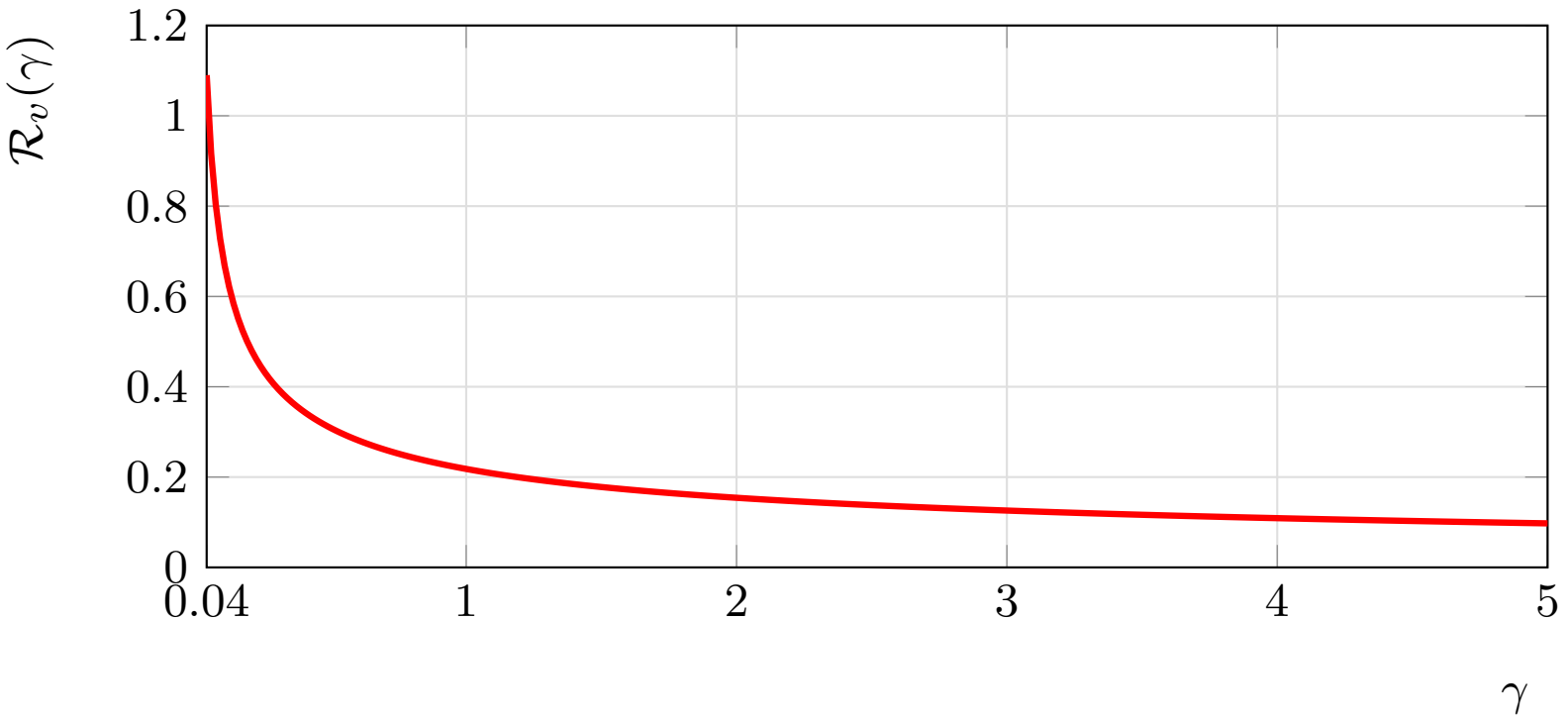
We conclude that the root-mean-square of center-of-mass velocity coincides with the expectation from operator-level Dirac theory for $\gamma=0.0475$ at which point the root-mean-square of jump length and position of the center-of-mass almost coincide. However, at $\gamma=0.0475$ both are by a factor of $\sim 3.5$ higher than the expectation from operator-level Dirac theory.

\section{Summary and Outlook}

In this letter we have investigated Zitterbewegung of the center-of-mass position in the droplet model \cite{MeinertHofmann2024} for the extended ball of radius $r_0$ that associates with the selfintersection of the center-vortex-loop in SU(2)$_{\rm e}$. In this model two breathing BPS monopoles (discontinuously) move through a thermal, stationary, and deconfining SU(2) Yang-Mills plasma background. Their locations are sampled independently and uniformly inside the allowed radius $\Rbar=3r_0/4$. For the prescribed single-period reset probability $p_i(\Delta t)=(\Delta t/\tau_i)^{1+\gamma}$ with $\gamma>0$ we obtain root-mean-square values of the center-of-mass velocity which, for small $\gamma$ are comparable to that of operator-level Dirac theory: the speed of light in vacuum. However, at these values of $\gamma$ the root-mean-square of center-of-mass position is about three time larger than that of operator-level Dirac theory being half of the reduced Compton wave length. This is due to the droplet being of a definite finite radius of the order of the Bohr radius \cite{MeinertHofmann2024} and the fact that operator-level
arguments on the basis of the Dirac equation do not appeal to any finite extent of the wave function used to describe the averages of these operators.

Schr\"odinger's and Pryce's analyses associate the time-dependent orbital and spin contributions with a conserved total angular momentum
\cite{Schrodinger:1930mpi,Pryce1948}. A follow-up investigation in the framework of the model of \cite{MeinertHofmann2024} would be an evaluation of the root-mean-square of total angular
momentum, decomposing into spin (carried by peripheral SU(2)$_{\rm e}$ center flux in terms of vortex-loop sections being attached to the droplet) and orbital angular momenta (plasma rotation plus angular momentum due to effective monopole motion) in the frame where $\E[\wcm(t)]=\mathbf 0$. Here, angular-momentum transfer between both contributions must be specified for each re-set of the monopole positions within the quantum equilibrium that produces a stable total angular momentum of $1/2$.

\section*{Acknowledgments}
Calculations, literature research, and some of the definitions in the stochastic
re-set model were supported by GPT-6 Luna (Extra High). Conceptual
input, validation of computational results, and essential writing of the text was performed by the authors.

\ccode{PACS Nos.: 03.65.Pm, 11.15.-q, 11.10.Wx}

\bibliographystyle{ws-mpla}
\bibliography{rep_qft_cosmo_e}

\begin{thebibliography}{10}

\bibitem{Breit1928}
G.~Breit, {\em Proc. Natl. Acad. Sci.} {\bf 14},   553  (1928).

\bibitem{Schrodinger:1930mpi}
E.~Schr\"odinger, {\it {\"Uber die kr\"aftefreie Bewegung in der
  relativistischen Quantenmechanik}}, in {\em Sitzungsberichte der Preussischen
  Akademie der Wissenschaften, Physikalisch-mathematische Klasse\/},  (1930),
  pp. 418--428.

\bibitem{MeinertHofmann2024}
J.~Meinert and R.~Hofmann, {\em Symmetry} {\bf 16},   1587  (2024).

\bibitem{Pryce1948}
M.~H.~L. Pryce, {\em Proceedings of the Royal Society of London. Series A:
  Mathematical and Physical Sciences} {\bf 195}, 62 (November 1948).

\bibitem{BarutBracken1981}
A.~O. Barut and A.~J. Bracken, {\em Phys. Rev. D} {\bf 23}, 2454  (1981).

\bibitem{LeeLu1998}
K.-M. Lee and C.-H. Lu, {\em Phys. Rev. D} {\bf 58},   025011  (1998).

\bibitem{KraanVanBaal1998II}
T.~C. Kraan and P.~van Baal, {\em Nucl. Phys. B} {\bf 533},   627  (1998).

\bibitem{Nahm1980}
W.~Nahm, {\em Phys. Lett. B} {\bf 90},   413  (1980).

\bibitem{Nahm1983-4}
W.~Nahm, {\it Selfdual monopoles and calorons}, in {\em Group Theoretical
  Methods in Trieste\/},  (1983), p. 189.

\bibitem{Diakonov2004}
D.~Diakonov, N.~Gromov, V.~Petrov and S.~Slizovskiy, {\em Phys. Rev. D} {\bf
  70},   036003  (2004).

\bibitem{bookHofmann}
R.~Hofmann, {\em The Thermodynamics of Quantum Yang-Mills Theory: Theory and
  Applications, 2nd Edition} (World Scientific Publishing Co Pte Ltd,
  Singapore, 01 2016).

\bibitem{Fodor2004}
G.~Fodor and I.~R{\'{a}}cz, {\em Physical Review Letters} {\bf 92},   151801
  (apr 2004).

\bibitem{Forgacs2004}
P.~Forg{\'{a}}cs and M.~S. Volkov, {\em Physical Review Letters} {\bf 92},
  151802 (apr 2004).

\bibitem{HofmannKaviani2012}
R.~Hofmann and D.~Kaviani, {\em Quant. Matt.} {\bf 1},  ~41  (2012).

\end{thebibliography}

\end{document}